\RequirePackage[T1]{fontenc}
\documentclass[journal,10pt,letterpaper]{IEEEtran}
\ifdefined\directlua

\usepackage{luacode,atbegshi}
\DeclareRobustCommand{\TNRminus}{{\font\symfont="[C:/Windows/Fonts/times.ttf]" at \csname f@size\endcsname pt\symfont −}}
\DeclareRobustCommand{\TNRpm}{{\font\symfont="[C:/Windows/Fonts/times.ttf]" at \csname f@size\endcsname pt\symfont ±}}
\DeclareRobustCommand{\TNRvar}[1]{{\font\symfont="[C:/Windows/Fonts/timesi.ttf]" at \csname f@size\endcsname pt\symfont #1}}
\begin{luacode*}
luatexbase.add_to_callback("process_input_buffer",function(s)
  if (status.filename or ""):sub(-4)==".bbl" then
    s=s:gsub("[-][-]+","-")
  end
  return s
end,"article.page.ranges")
local faces = {}
function add_tnr(face, id)
  local f = font.getfont(id)
  faces[face .. f.size] = id
end
local codes = {[13]=0x201a,[14]=0x2039,[15]=0x203a,[16]=0x201c,[17]=0x201d,
  [18]=0x201e,[19]=0xab,[20]=0xbb,[21]=0x2013,[22]=0x2014,[23]=0x200c,
  [39]=0x2019,[96]=0x2018,[127]=45}
for i=33,126 do
  if not ((i>=65 and i<=90) or (i>=97 and i<=122)) then codes[i]=codes[i] or i end
end
local styles = {ptmr8t='r',ptmrc8t='r',ptmri8t='i',ptmro8t='i',
   ptmb8t='b',ptmbc8t='b',ptmbi8t='bi',ptmbo8t='bi'}
local glyph,hbox,vbox=node.id("glyph"),node.id("hlist"),node.id("vlist")
function typeset_marks(head)
  if not head then return end
  for n in node.traverse(head) do
    if n.id==glyph and codes[n.char] then
      local old=font.getfont(n.font)
      local style=styles[old.name]
      if style then
        local new=assert(faces[style..old.size],"Missing TNR size: "..style..old.size)
        local width=n.width
        n.char=codes[n.char]
        n.font=new
        if width~=n.width then
          local k=node.new("kern",1)
          k.kern=width-n.width
          node.insert_after(head,n,k)
        end
      end
    elseif n.id==hbox or n.id==vbox then typeset_marks(n.list) end
  end
end
\end{luacode*}
\DeclareRobustCommand{\TNRload}[3]{\begingroup
  \font\tempface="[C:/Windows/Fonts/#2.ttf]" at #3pt\relax
  \directlua{add_tnr('#1',font.id('tempface'))}\endgroup}
\DeclareRobustCommand{\TNRsize}[1]{\TNRload{r}{times}{#1}\TNRload{i}{timesi}{#1}\TNRload{b}{timesbd}{#1}\TNRload{bi}{timesbi}{#1}}
\TNRsize{6}\TNRsize{7}\TNRsize{8}\TNRsize{9}\TNRsize{10}\TNRsize{11}\TNRsize{12}\TNRsize{24}
\AtBeginShipout{\directlua{typeset_marks(tex.box[\number\AtBeginShipoutBox].list)}}
\DeclareRobustCommand{\TNRtau}{\TNRvar{τ}}
\else

\usepackage{textcomp}
\DeclareRobustCommand{\TNRminus}{\textminus}
\DeclareRobustCommand{\TNRpm}{\textpm}
\DeclareRobustCommand{\TNRvar}[1]{\textit{#1}}
\DeclareRobustCommand{\TNRtau}{\ensuremath{\tau}}
\fi
\usepackage{amsmath,graphicx,booktabs,array,tabularx}
\usepackage[nocompress]{cite}
\usepackage{stfloats}

\usepackage{xcolor}
\definecolor{refblue}{RGB}{0,0,195}
\usepackage[unicode=true,colorlinks=true,citecolor=refblue,linkcolor=refblue,urlcolor=refblue]{hyperref}
\hypersetup{pdftitle={Asynchronous Cooperative ISAC: Architecture, Mechanisms, and Enabling Technologies},
pdfauthor={Jiayao Shao, Zhendong Li, Wenjie Wang, Zhou Su, Changsheng You, and Wen Chen}}

\newcommand{\paperemail}[1]{\href{mailto:#1}{\mbox{\textcolor{black}{#1}}}}
\title{Asynchronous Cooperative ISAC: Architecture, Mechanisms, and Enabling Technologies}
\author{Jiayao Shao, Zhendong Li, Wenjie Wang, Zhou Su, Changsheng You, and Wen Chen\thanks{\rightskip=0pt plus 1em\relax\hyphenpenalty=10000\relax Jiayao~Shao, Zhendong~Li, and Wenjie~Wang are with the School of Information and Communication Engineering, Xi'an Jiaotong University, Xi'an, China (e-mail: \paperemail{shaojiayao@stu.xjtu.edu.cn}, \paperemail{lizhendong@xjtu.edu.cn}, \paperemail{wjwang@mail.xjtu.edu.cn}).
Zhou~Su is with the School of Cyber Science and Engineering, Xi'an Jiaotong University, Xi'an, China (e-mail: \paperemail{zhousu@ieee.org}).
Changsheng~You is with the Department of Electronic and Electrical Engineering, Southern University of Science and Technology, Shenzhen, China (e-mail: \paperemail{youcs@sustech.edu.cn}).
Wen~Chen is with the School of Integrated Circuits, Shanghai Jiao Tong University, Shanghai, China (e-mail: \paperemail{wenchen@sjtu.edu.cn}).}}
\IEEEaftertitletext{\vspace{-2\baselineskip}}
\begin{document}
\bstctlcite{magazineStyle}
\maketitle
\flushbottom

\begin{abstract}
Integrated sensing and communication (ISAC) enables radio stations to sense their surroundings through echoes of communication signals. In cooperative sensing, stations combine different views of a target to estimate its position and velocity. With clock asynchronism, timing offsets bias the inferred path lengths, and frequency offsets can make a stationary target appear to move. Echoes on the same link share these offsets, whose signs reverse when the stations exchange roles. We examine four mechanisms that exploit this structure for delay and Doppler estimation. Locally, receivers can cancel a shared phase rotation or estimate offsets from a reference. Cooperating stations can jointly estimate clock differences or cancel offsets by combining reciprocal echoes. \mbox{Model-based} signal processing, structured tensor analysis, and \mbox{model-guided} learning can help match paths and estimate their parameters. In our case study, reverse probing on a link with a weak direct signal improves positioning over local calibration, while its effect on velocity accuracy depends on echo strength. We conclude by outlining research directions in network observability, resource allocation, and distributed fusion for cooperative ISAC.
\end{abstract}

\section{Introduction}\label{sec:intro}
\IEEEPARstart{C}{ooperative} integrated sensing and communication (ISAC) brings together radio stations that illuminate a common scene, receive echoes from different directions, and exchange sensing information. Beyond extending coverage, a second view can reveal motion that the first misses. In a plane, the delay of an echo places the target on an ellipse with the two stations at its foci. Motion tangent to the ellipse produces zero instantaneous Doppler. At a second site, the delay defines another ellipse. The same motion generally crosses this ellipse, changing the length of the second path. The angles at which the ellipses meet affect how well the network can estimate both position and velocity. The cooperative sensing framework in~\cite{yang2026japs} exploits these complementary views by combining echoes from synchronized base stations.

With independent clocks, a measured delay can place the target on the wrong ellipse. Even if the stations agree on a transmission schedule, one clock marks the departure of a signal and another marks its arrival. The difference in their readings includes both the travel time and a clock offset. The receiver may resolve two nearby echoes precisely and still assign the wrong delay to both. Similarly, a mismatch between carrier frequencies can mimic motion. Correcting the entire frequency shift to decode a packet can erase the Doppler of interest. The network survey in~\cite{r02} relates the required degree of synchronization to how stations cooperate. The bistatic sensing tutorial in~\cite{r03} approaches the problem from the receiver's perspective, explaining how to estimate or cancel offsets. Bounds on delay accuracy~\cite{r15} quantify the roles of bandwidth and clock uncertainty. Receivers of the same transmission may have different calibration references. Some receive a direct signal of known travel time, while others observe only reflections.

Whether reflections alone suffice depends on the sensing task. To measure changes in path length, a receiver can align successive delay profiles using stable features of the scene~\cite{r04}, even when their distances are unknown. Locating a target by intersecting ellipses requires absolute path lengths. Surveyed reflectors~\cite{r05} can supply the missing delay reference. For a moving receiver, Doppler shifts from stationary reflectors~\cite{r14} help separate its own motion from that of a target. Receivers can also exploit the way clock offsets recur across measurements. Within a station, the ratio of channel responses to the same pilot~\cite{r09} can suppress a common phase rotation while preserving spatial information. Across stations, common targets help align active and passive measurements~\cite{r07}. Exchanging transmitter and receiver roles on a reciprocal path preserves the physical delay and Doppler at a common instant while reversing the signs of the clock offsets~\cite{r08}. The common shift across paths on the same link helps the receiver in~\cite{r10} associate echoes across stations.

The resources available for sensing and communication determine which of these relationships the network can exploit. Signal bandwidth, observation time, and array aperture govern delay, Doppler, and angular resolution, respectively. The transmission schedule specifies which stations illuminate the scene and which listen. Backhaul capacity influences whether they exchange complex samples or compact path estimates. To connect network design with receiver processing, we distinguish what a station can infer independently from what requires cooperation. Our analysis of four mechanisms for mitigating asynchronism identifies which echoes can share a clock correction and which physical quantities direct cancellation preserves. We then examine how signal processing, tensor analysis, and \mbox{model-guided} learning exploit these relationships. Our case study compares positioning and velocity accuracy under four probing schedules with a fixed symbol budget. Open challenges include maintaining network observability, scheduling transmissions, and sharing \mbox{calibration uncertainty} across stations.

\section{Cooperative Architecture and~Asynchronous~Observations}\label{sec:architecture}
\subsection{Distributed Reception and Observation Exchange}
\begin{figure}[!t]
\centering\includegraphics[width=\columnwidth,trim=178bp 18bp 212.32bp 53.96bp,clip]{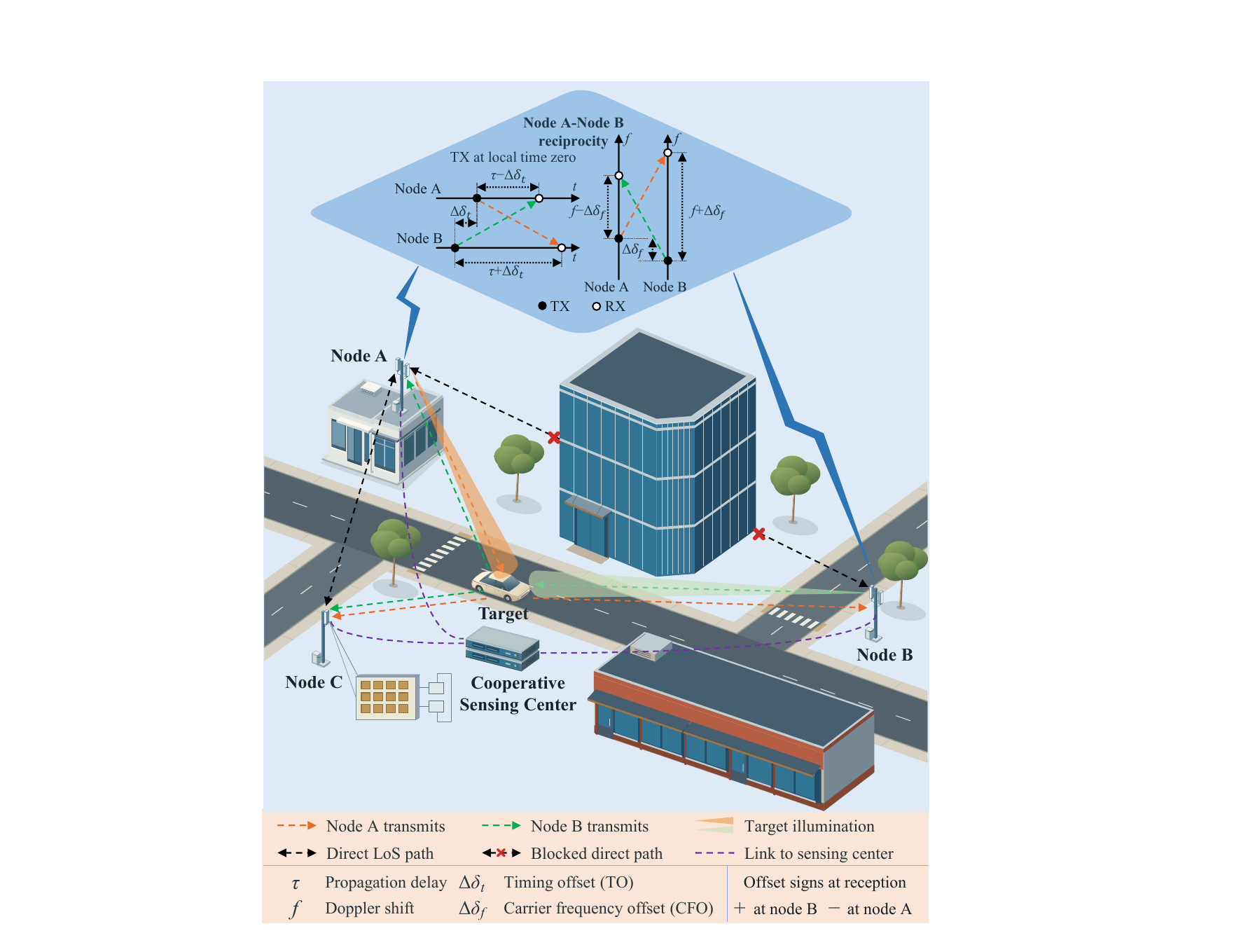}
\caption{Cooperative ISAC architecture with independent station clocks.}
\label{fig:architecture}
\end{figure}
In the cooperative architecture of Fig.~\ref{fig:architecture}, a sensing center combines observations acquired at distributed receivers~\cite{yang2026japs,r02}. Receivers observing the same transmitted waveform may have different propagation paths available for calibration. When node~A illuminates the target, both node~B and node~C receive echoes. The building blocks the direct path to node~B but leaves the reflected path clear. Node~C also receives the signal directly from node~A. Since the two sites are fixed and their positions are known, the line-of-sight (LoS) path has a known propagation delay and zero physical Doppler. Node~C can use the direct signal to calibrate the target echo from the~same~transmission.

When node~B illuminates the same target, node~A receives the echo along the reciprocal path. At a common instant, both directions have the same physical delay and Doppler. With stable clocks, the offsets enter the two readings with opposite signs. At node~C, in contrast, switching transmitters changes both the propagation path and the clock pair. Even a stationary target can therefore yield two different apparent Doppler shifts. For node~C to reuse its calibration when the transmitter changes, it also needs the relative timing and frequency offsets between the two transmitters.

Backhaul capacity determines how stations divide processing between the receivers and the sensing center. Complex samples and their acquisition indices allow the center to combine antenna channels or jointly fit several paths. To reduce traffic, receivers can instead report delays and Doppler shifts together with the transmitter, receiver, target identity, and measurement time. Processing that requires the original inter-antenna phases must then take place locally. Even compact reports can identify estimates that share a calibration error. If a station calibrates two echo delays against the same direct signal, an error in the reference delay shifts both estimates equally. It cancels in their difference but remains in their average. Assuming independence can therefore overstate the precision of the average and understate that of the difference. Receivers can tag the echoes that share a reference and report its uncertainty once for the group. This information lets the center distinguish the contribution of the shared reference from errors specific to each target.

\begin{figure*}[!t]
\centering\includegraphics[width=\textwidth]{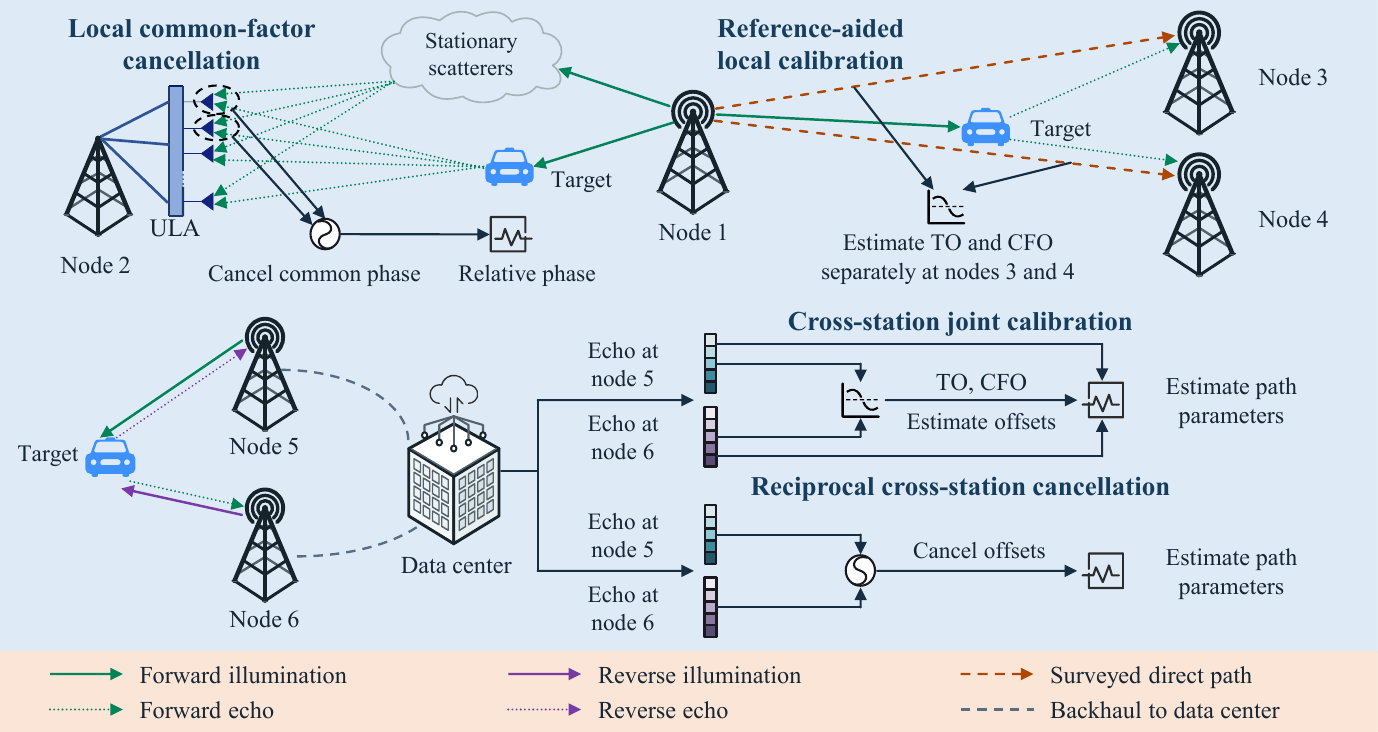}
\caption{Local and cross-station approaches to clock offset estimation and cancellation.}
\label{fig:mechanisms}
\end{figure*}
\subsection{Clock Asynchronism in Sensing Observations}
\looseness=1 Interpreting these reports requires separating physical propagation effects from the clock offsets of each transmitter-receiver pair. The physical delay is the propagation time from the transmitter to the target and then to the receiver. Multiplying this delay by the propagation speed gives the total bistatic path length. Dividing the rate of path shortening by the wavelength gives the physical Doppler. Lengthening paths produce negative Doppler shifts. For calibrated radio chains and nearly constant offsets over a packet, the apparent delay equals the propagation delay plus a timing offset (TO), up to measurement error. The apparent Doppler similarly combines physical Doppler with a carrier frequency offset (CFO). Here, TO denotes the receiver clock reading minus the transmitter clock reading at the same instant. The CFO is the transmit carrier frequency minus the receiver oscillator frequency. In a multicarrier signal, the two offsets affect the phase slopes across subcarriers and successive symbols, respectively~\cite{r03}. At a single receiver, the common TO leaves the interval between two echoes of one transmission unchanged. Adding this interval to the first echo's known propagation delay yields the second echo's delay. If the first echo has zero physical Doppler, its measured frequency shift gives the CFO. Subtracting that offset from the second echo's measured shift reveals its \mbox{physical Doppler}.

Adding a receiver and reversing a link provide different information. When node~B and node~C receive the same transmission, differences in apparent Doppler reflect both the viewing geometry and the receiver oscillators. By contrast, reversing the path between node~A and node~B preserves its length and rate of change at a common epoch. In the inset of Fig.~\ref{fig:architecture}, filled and open markers denote transmission (TX) and reception (RX). Under the illustrated timing convention, the horizontal separation between transmission markers gives the TO magnitude. The offsets add to the physical delay \TNRtau{} and Doppler \TNRvar{f} at node~B and enter with opposite signs at node~A. For stable offsets and negligible measurement error, the forward-minus-reverse differences give twice the TO and CFO, respectively. To estimate both offsets, the stations must account for changes in path length and path rate~between~probes.

\section{Mechanisms for Asynchronism Mitigation}\label{sec:mechanisms}
The same reciprocal echoes can reveal either a clock difference or a physical delay. Fig.~\ref{fig:mechanisms} distinguishes local observations from those shared across stations. In either setting, receivers can estimate the offsets for calibration or combine observations to cancel them directly.
\begin{table*}[t]
\centering
\caption{Mechanisms for Asynchronism Mitigation}
\label{tab:mechanisms}
\begingroup
\setlength{\tabcolsep}{6.5pt}
\renewcommand{\arraystretch}{1.24}
\normalsize
\begin{tabularx}{\textwidth}{@{}>{\raggedright\arraybackslash}p{0.205\textwidth}
>{\raggedright\arraybackslash}p{0.182\textwidth}
>{\raggedright\arraybackslash}p{0.214\textwidth}
>{\raggedright\arraybackslash}X
>{\centering\arraybackslash}p{0.094\textwidth}@{}}
\toprule
\textbf{Mechanisms} & \textbf{Observations} & \textbf{Operations and outputs} & \textbf{Key conditions} & \textbf{Refs.}\\
\midrule
Local common-factor cancellation & Same-source array samples with a shared oscillator & Form a ratio or conjugate product to retain relative phase & Aligned tones and symbols, a usable denominator for ratios & \cite{r03,r09}\\
\addlinespace[8pt]
Reference-aided\newline local calibration & Surveyed path or stable return & Estimate link offsets or align packets to a reference & Known delay for timing, known Doppler for frequency, stable paths for alignment & \cite{r04,r05}\\
\addlinespace[8pt]
Cross-station\newline joint calibration & Active/passive pairs, common pilots or reciprocal paths & Infer a clock difference or a path-dependent shift & Account for differences in path length and path rate to infer a clock correction & \cite{r07,r08}\\
\addlinespace[8pt]
Reciprocal cross-station cancellation & Paired forward and reverse echoes & Average paired estimates or halve product slopes to recover delay and Doppler & Compatible measurement times and stable clock offsets & \cite{r10}\\
\bottomrule
\end{tabularx}
\endgroup
\end{table*}

\subsection{Local Common-Factor Cancellation}\label{sec:localdiff}
At node~2 in Fig.~\ref{fig:mechanisms}, the elements of a uniform linear array (ULA) sample the signal from node~1 on the same tone and symbol. With a shared receive oscillator, the TO and CFO contribute a common phase factor. The ratio of two channel responses cancels this factor. Multiplying one response by the conjugate of the other also cancels the common phase and retains the product of the magnitudes~\cite{r03}. This avoids division, but a deep fade still obscures the phase. For a single plane wave and calibrated channels, the phase difference gives the projected antenna spacing along the arrival direction, modulo a wavelength. The receiver thus retains directional information but loses the propagation delay and Doppler shift common to~both~channels.

\looseness=1 When several paths reach the array, each cross-term in the conjugate product evolves at the Doppler difference of its two paths. For fixed radios, a static return can therefore expose a moving target's Doppler in a cross-term. Two moving returns yield a beat frequency that by itself identifies neither Doppler. Taking a ratio mixes the arrivals nonlinearly and amplifies noise near a denominator null. The channel state information (CSI) ratio method in~\cite{r09} uses a multivariate Taylor expansion to resolve multiple moving targets when the static component in the denominator dominates the moving returns. Shifting every \mbox{delay} equally leaves the ratio unchanged. Recovering absolute delays therefore requires additional information, which this method obtains by estimating the static channel response \mbox{during the training phase}.

\subsection{Reference-Aided Local Calibration}
\looseness=1 Surveyed reference paths can restore an absolute delay scale. In Fig.~\ref{fig:mechanisms}, nodes~3 and~4 use their respective distances from node~1 to predict the direct-path delays. All three stations are fixed, so the direct paths have zero physical Doppler. The two receivers can measure different frequency shifts because their oscillators are independent. Each can estimate its offsets relative to node~1 jointly with path gains and target parameters. Resolving the reference also permits separate offset estimation followed by correction of the target echoes. For stable offsets, a correction applies to echoes traversing the same transmit and receive chains on that link. Timing errors in the reference therefore shift all the estimated delays together, even for targets that are well separated \mbox{in bistatic range}.

Stable returns of unknown delay can reveal timing changes between successive packets. The receiver in~\cite{r04} aligns packets by correlating delay profiles and tracks a static return to correct their phase. For fixed radios, a static reflector of unknown location can anchor frequency while leaving the initial TO unresolved. Surveyed anchors can supply the missing geometry. In the plane, relative ranges and departure angles to two known anchors constrain the transmitter position when the three sites are noncollinear~\cite{r05}. Comparing an observed anchor delay with the predicted travel time then gives the initial TO. When local observations leave an offset unresolved, another station can contribute a complementary measurement.

\subsection{Cross-Station Joint Calibration}
In joint active and passive sensing, common targets help align echoes of local and remote transmissions~\cite{r07}. The shift includes target-dependent propagation differences. Even when their direct link is blocked, node~A and node~B may receive a common pilot from node~C over surveyed paths. Each receiver subtracts its own direct-path delay. With all three stations fixed, neither direct path contributes physical Doppler. Differencing the timing and frequency residuals (node~B minus node~A) eliminates the clock terms of node~C. With one clock per transceiver, these differences estimate the forward TO and CFO. Pilot estimation errors then propagate to every echo sharing this correction.

The upper branch at the data center in Fig.~\ref{fig:mechanisms} exploits reciprocity when the propagation delay and Doppler are unknown. Node~6 receives the forward echo and node~5 receives the reverse echo. At a common epoch, the physical terms cancel in the forward-minus-reverse differences. The delay and Doppler half-differences estimate the TO and CFO, respectively. The path estimator uses these offsets together with both original records. For probes at different times, changes in path length and path rate can bias the TO and CFO estimates. Bistatic signal matching~\cite{r08} multiplies a compressed channel by the conjugate of its reciprocal counterpart. Matched terms reinforce the phase slopes associated with twice the offsets, whereas cross-terms also contain propagation differences. These cross-terms can produce competing peaks. While the offsets remain stable, the correction can extend to echoes observed in only one direction on that link~\cite{r10}.

\subsection{Reciprocal Cross-Station Cancellation}\label{sec:reciprocal}
The lower branch in Fig.~\ref{fig:mechanisms} uses the same two records to recover the physical path parameters directly. For stable offsets and a common epoch, averaging the apparent delays or Doppler shifts cancels the opposite clock terms. Equivalently, one can subtract half the forward-minus-reverse difference from the forward reading. The distinction matters when a second target lies outside the reverse beam. Joint calibration can transfer the correction to its forward echo on the same link, whereas direct averaging requires a reverse echo from that target. If the path length varies linearly between probes, the average delay still gives its midpoint value, but the difference also reflects motion.

Cancellation can also take place before the receiver fits the phase slopes~\cite{r10}. Each station compresses a resolved echo into two vectors, one for delay and the other for Doppler. After phase alignment, each station combines all its symbols to retain the phase slope across tones. For Doppler, it combines tones at each symbol index common to both records. The stations send these vectors and path descriptors to the sensing center. For each matched pair, the center multiplies corresponding entries without conjugation. With equal tone spacings and symbol periods in the two directions, the clock terms cancel and the physical slopes double. Different initial phases affect the intercept but leave the slopes unchanged. Within the unambiguous range of each product, the center halves the fitted slopes and converts them to delay and Doppler using the tone and symbol spacings. Table~\ref{tab:mechanisms} summarizes the four mechanisms and their operating conditions.

\section{Key Enabling Technologies}\label{sec:technologies}
Local calibration may require separating a reference signal from overlapping target echoes. When applied to individual echoes, both processing branches at the data center in Fig.~\ref{fig:mechanisms} require matching paths across stations. Fig.~\ref{fig:technologies} illustrates three approaches to path association and parameter estimation in cooperative sensing.

\subsection{Model-Based Signal Processing}
In orthogonal frequency-division multiplexing (OFDM), phase slopes across tones, symbols, and antenna elements encode apparent delay, apparent Doppler, and spatial frequency. For a surveyed path, the deviations from known delay and Doppler give the TO and CFO. On a given tone and symbol, differencing channel phases cancels their common rotation. Across snapshots, timing changes can smear a static return in delay. The subspace receiver in~\cite{r06} aligns snapshots and resolves the remaining timing ambiguity using a static channel calibrated by two-way measurements in the absence of moving targets. It then tracks each resolved path's complex gain across snapshots. Removing the common phase rotation with the static response preserves the phase evolution due to motion. For a constant path rate, the slope of this phase in cycles per second gives the physical Doppler shift.

\begin{figure}[!t]
\centering\includegraphics[width=\columnwidth]{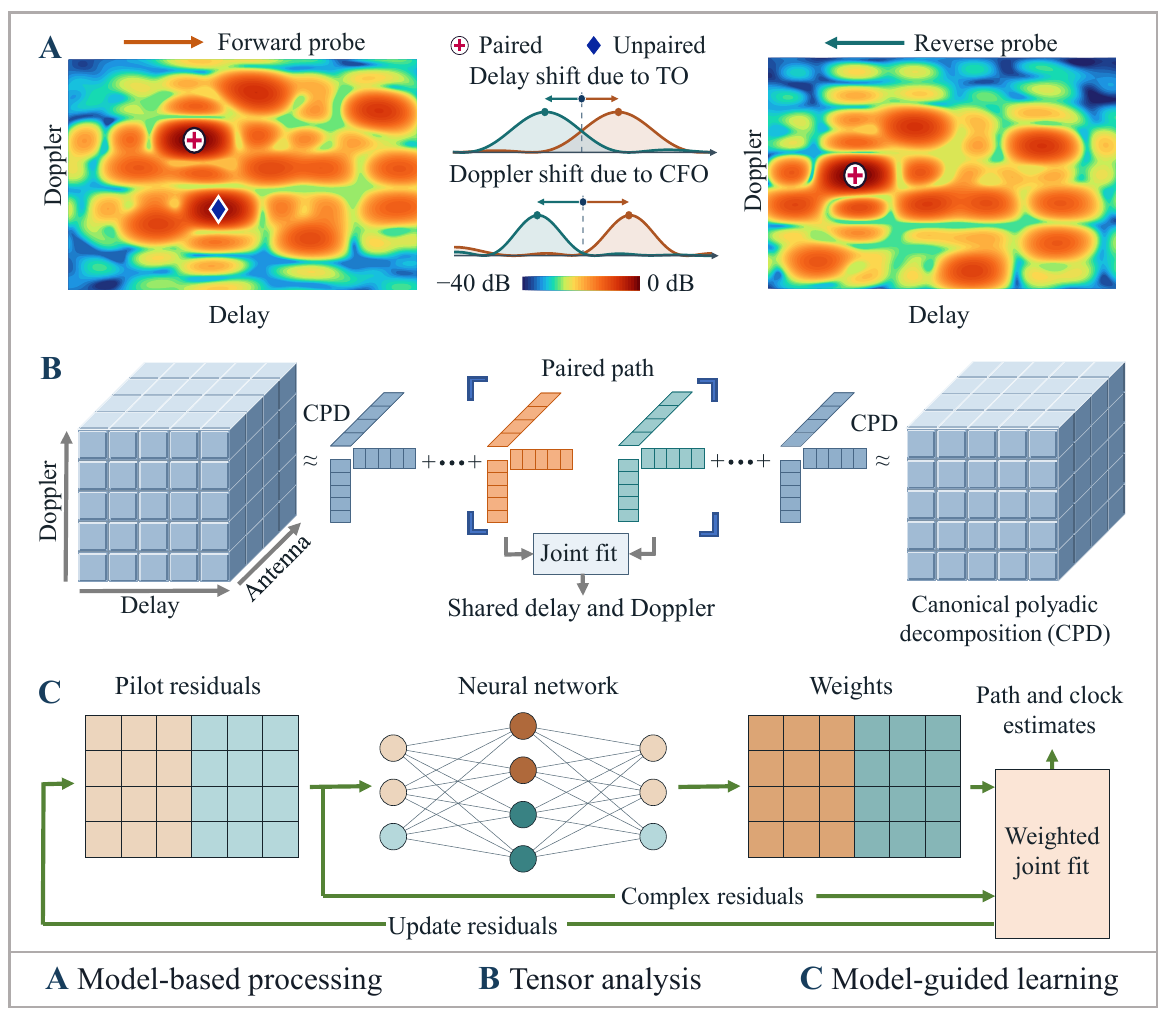}
\caption{Processing reciprocal echoes for delay and Doppler estimation.}
\label{fig:technologies}
\end{figure}

The forward and reverse delay-Doppler maps in Fig.~\ref{fig:technologies} share a common power scale. Normalizing each profile to its peak highlights the relative shifts of the paired echoes. The circled peaks correspond to the same target. Their apparent delays and Doppler shifts straddle the physical values marked by the dashed lines. With stable offsets and negligible changes in path length and path rate between probes, the peak separations along the delay and Doppler axes are twice the magnitudes of the TO and CFO, respectively. The diamond marks a second echo observed only in the forward direction. Either forward peak could match the reverse peak if clock offsets were unrestricted. Bounds on the offsets can rule out one candidate. With several shared paths, the same clock offsets must explain all pairs~\cite{r10}. For the indicated match, the midpoint estimates physical delay and Doppler at a common epoch. The displacement from the midpoint to the forward peak estimates the offsets. Subtracting this displacement corrects the unpaired peak as well. Errors in the reverse peak shift both corrected estimates together. Errors in the paired forward peak shift them in opposite directions.

\subsection{Structured Tensor Analysis}
When peaks overlap, a receiver can exploit the structure of the samples across tones, symbols, and antennas. Under a separable model, each path contributes an outer product of three vectors. Canonical polyadic decomposition (CPD) expresses the tensor as a sum of such products. Even when two paths have similar delays, distinct spatial signatures can help separate them. For local calibration, identifying a reference among these paths lets the receiver estimate offsets from its known delay and Doppler. In massive multiple-input multiple-output ISAC, channel estimation and target sensing admit the same CPD model under common training~\cite{r11}. Two tensor decompositions can share a factor related to the \mbox{CFO between stations}~\cite{r12}.

In Fig.~\ref{fig:technologies}, transforms across tones and symbols give the tensors their delay and Doppler dimensions. The brackets identify components corresponding to the same path in the forward and reverse decompositions. The two arrays generally have different steering vectors. Independent decompositions may return the paths in different orders and assign different complex scalings to their factors. In the original sample domain, scaling a factor by a complex constant leaves its phase increments unchanged. The increments across tones and symbols therefore still yield the apparent delay and Doppler. For matched paths, a joint fit could impose common physical parameters with opposite clock shifts. Any two apparent delays define a midpoint and an offset. Additional path pairs help resolve association ambiguities because their offset estimates must agree within measurement uncertainty.

\subsection{Model-Guided Artificial Intelligence}
The joint fit specifies which parameters the paths share. Model-guided artificial intelligence (AI) can help determine how individual samples contribute to the fit. In~\cite{r13}, the network unfolds iterations of symbol detection, passive sensing, and channel reconstruction. The receiver uses the reconstructed channel to refine the symbol estimates that enter the next sensing step. For local calibration, learned weights could limit the influence of interference on a reference pilot. Once a reciprocal pair has been reduced to two delay readings, however, the midpoint and half-difference fit both exactly. Changing their relative weights cannot move the midpoint.

Weights can influence a phase slope fitted to many pilots. In Fig.~\ref{fig:technologies}, provisional path and clock estimates predict complex pilot samples in both directions. The neural network could assign each sample a weight based on the residuals. The weighted fit would impose equal physical delays and Dopplers, opposite clock shifts, and separate complex gains. The new estimates would update the residuals. Matched paths share the same TO and CFO, but unequal interference may call for different weights at each receiver. Downweighting pilots near the band edges narrows the effective bandwidth for delay estimation. Discounting the earliest and latest symbols shortens the observation for Doppler estimation. Comparing learned and uniform weights as interference moves across the same pilot grid could reveal when suppression outweighs this loss of precision.

\setcounter{topnumber}{1}
\section{An Illustrative Case Study}\label{sec:case}

We compare four probing schedules for estimating position and velocity from two bistatic links. Each link uses two packets for either a longer forward observation or reciprocal probing. Node~A, node~B, and node~C are fixed at (0, 0), (100, 0), and (0, 100)~m, respectively. The direct path between node~A and node~B, blocked in Fig.~\ref{fig:architecture}, is weak but measurable here. The direct-path signal-to-noise ratio (SNR) is \TNRminus{}24~dB at node~B and \TNRminus{}6~dB at node~C. Both links observe two targets drawn uniformly from 4~m squares centered at (50, 60) and (50, 120)~m. They travel at 1.25 to 1.55~m/s within 10 degrees of south and north, respectively. Independent station timing and frequency offsets are uniform within \TNRpm{}25~ns and \TNRpm{}100~Hz and constant over a frame.

\begin{figure}[t]
\centering\includegraphics[width=\columnwidth]{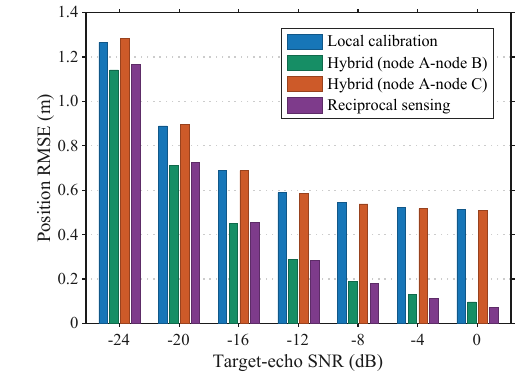}
\caption{Position RMSE versus target-echo SNR for four probing schedules.}
\label{fig:position}
\end{figure}
\begin{figure}[t]
\centering\includegraphics[width=\columnwidth]{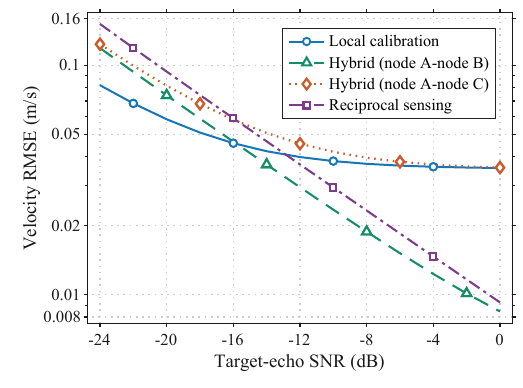}
\caption{Velocity RMSE versus target-echo SNR for four probing schedules.}
\label{fig:velocity}
\end{figure}
\looseness=1 The two links occupy separate time slots. Each 3.22~ms packet carries 180 known OFDM symbols on 180 tones spaced 60~kHz apart at 26~GHz. Each schedule uses 720 equal-energy symbols with one active receiver per symbol. Switching time is negligible. With \emph{local calibration}, node~A sends all four packets. Each receiver corrects both echo delays by subtracting the difference between measured and known direct-path delays. The direct signal also reveals the CFO and interpacket phase jump. With \emph{reciprocal sensing}, each link carries one packet in each direction. The center averages each target's forward and reverse estimates of delay and Doppler. The \emph{hybrid} schedules use reciprocal sensing on the link named in parentheses and local calibration on the other. Target-echo SNR uses the sum of both nominal echo powers per tone and symbol at the unit-gain port before separation. Both directions have equal nominal SNR, with the farther echo 3~dB weaker. Reference and noise powers remain fixed. Inverting the calibrated two-port response (unit gain, 0.2 cross-response) separates echoes from the reference and correlates the initially independent complex Gaussian noise samples. The receiver alternately subtracts each fitted echo and refines the other echo's \mbox{delay-Doppler peak}.

\looseness=1 The targets retain their delay order across links, so the center pairs echoes by measured delay. The packet pairs have midpoints 6.43~ms apart. The center aligns path lengths to the frame midpoint using measured Doppler shifts, positive for shortening paths. It fits the position within the monitoring region (20 to 80~m east and 30 to 140~m north of node~A) and solves for velocity using the path gradients at that position. The root-mean-square error (RMSE) for each vector pools squared Euclidean errors over both targets in 1,000 independent scenes shared by all schedules. Both hybrid schedules in Fig.~\ref{fig:position} use one reverse probe. With \TNRminus{}8~dB echoes, assigning that probe to node~B (weak reference) instead of node~C (strong reference) reduces position RMSE from 0.54 to 0.19~m. Both directions retain the full bandwidth, and averaging delays bypasses the weak reference at node~B. When node~B relies on that reference, stronger echoes sharpen the target peaks but leave the reference uncertainty unchanged. Position RMSE then levels off at~high~echo~SNR.

Velocity accuracy also depends on the observation time in each direction (Fig.~\ref{fig:velocity}). Bidirectional probing halves the coherent interval for each Doppler fit from 360 to 180 symbols. With \TNRminus{}20~dB echoes, switching from local calibration to Hybrid (node~A-node~B) lowers position RMSE from 0.89 to 0.71~m but raises velocity RMSE from 0.058 to 0.074~m/s. As echoes strengthen, the weak reference increasingly limits local calibration. At \TNRminus{}8~dB, the same switch lowers velocity RMSE from 0.037 to 0.019~m/s. Compared with this hybrid schedule, reciprocal sensing on both links reduces position RMSE by about 1~cm but raises velocity RMSE to 0.023~m/s. With faint echoes, noise obscures small phase changes over a short interval. Extending the forward observation can then improve velocity accuracy even when positioning benefits from a reverse probe.
\section{Challenges and Future Directions}\label{sec:future}
The observations available for calibration can change as targets move and communication traffic shifts between stations. The loss of a single reference can affect which targets the network can locate, when stations should transmit, and how much confidence they can place in a shared track.
\subsection{Observability in Evolving Sensing Networks}
Suppose node~B loses its timing reference while node~C retains its own. With only forward delays at one instant, the calibrated link to node~C places each target on an ellipse. Varying the assumed TO at node~B shifts all inferred path lengths on that link equally. Where the ellipses cross at a nonzero angle, a small shift moves each intersection along the calibrated ellipse without changing either measured delay. Adding targets can thus leave the TO ambiguous. One time-aligned pair of reciprocal echoes can constrain the TO for all compatible paths on that link~\cite{r10}. Future trackers could combine models of motion and clock drift to predict when each target's position uncertainty will exceed a given tolerance as viewing angles change. The network could schedule recalibration before the first track reaches that limit.

\subsection{Joint Scheduling of Communication and Sensing}
The time to the next tracking update can guide transmitter selection. For faint echoes on the weak-reference link, a reverse probe improves positioning, while a second forward probe favors velocity estimation (Figs.~\ref{fig:position} and~\ref{fig:velocity}). Predicted position uncertainty at the next update could reconcile these objectives. With a longer wait, velocity uncertainty contributes more to the prediction, so a longer forward observation may become preferable. The prediction should retain the correlation between position and velocity errors, since the estimated position determines the directions onto which velocity is projected. Within a single tracking update, communication traffic can separate consecutive probes, extending the interval available for measuring phase evolution. Coherent Doppler estimation across that gap requires determining how many full cycles elapsed. Phase slopes within each packet could help resolve this ambiguity, while a stable reference in both could reveal a phase jump. To weigh calibration accuracy against acquisition delay, the scheduler could compare phase tracking from ordinary traffic alone with tracking aided by a dedicated reference. For each schedule, the sensing center would predict position uncertainty at a common reporting deadline using only measurements received by then.

\subsection{Distributed Fusion with Shared Clock Uncertainty}
Errors that cancel in a delay difference can still affect the estimated separation between targets. With local calibration in Fig.~\ref{fig:position}, an error in the direct-path delay at node~B shifts both inferred path lengths on that link by the same amount. Holding the measurements at node~C fixed confines each target to its own ellipse. The same timing error can therefore move the two position estimates in different directions along these ellipses. Predicting uncertainty in the distance between them requires knowing how their position errors vary together. During handover, stations could identify tracks that share a reference and report its timing uncertainty along with each position's sensitivity to the correction. Future studies could compare these compact reports with full covariance exchange at the same backhaul rate. One test is whether confidence intervals for target separation retain their nominal coverage after repeated handovers.

\section{Conclusion}\label{sec:conclusion}
Cooperation provides complementary views of a target and helps separate propagation effects from clock offsets. Local processing can preserve relative phase or anchor absolute delays to a reference. Joint calibration can correct unpaired echoes, while reciprocal cancellation recovers delay and Doppler for paired paths. Signal models and tensor decompositions help identify paths, and learned weights could refine the fit. In our case study, reversing one probe on the weak-reference link improved positioning over local calibration, while its effect on velocity accuracy depended on echo strength. Finally, we have outlined open challenges and future directions, envisioning 6G networks that account for clock uncertainty when scheduling probes and fusing observations.

\bibliographystyle{IEEEtran}
\bibliography{references}
\end{document}